\documentclass[preprint,12pt,nopreprintline]{elsarticle}
\usepackage[T1]{fontenc}
\usepackage{amsmath,amssymb}
\usepackage[hidelinks]{hyperref}
\usepackage{xcolor}
\hypersetup{pdfauthor={Ki-Young Choi, Yu Seon Jeong, Seong Moon Yoo}}
\biboptions{numbers,sort&compress}
\newcommand{\vect}[1]{\boldsymbol{#1}}
\numberwithin{equation}{section}
\makeatletter
\ifdefined\appto
  \appto\ps@pprintTitle{\appto\@oddfoot{\unskip}}
\fi
\makeatother

\begin{document}
\setlength{\textfloatsep}{12pt plus 2pt minus 2pt}
\begin{frontmatter}
\title{Propagation of supernova neutrinos in a dark medium}

\author[skku]{Ki-Young Choi}
\author[skku]{Yu Seon Jeong}
\author[skku]{Seong Moon Yoo\corref{cor1}}
\ead{castledoor@skku.edu}
\address[skku]{Department of Physics and Institute of Basic Science,
Sungkyunkwan University, 2066~Seobu-ro, Jangan-gu, Suwon, Gyeonggi-do 16419,
Republic of Korea}
\cortext[cor1]{Corresponding author.}

\begin{abstract}
The arrival times of supernova neutrinos constrain the vacuum neutrino mass through a time delay, and coherent forward scattering on dark matter can also delay neutrinos by modifying their dispersion relation.
Using Hamiltonian ray optics, we derive the time delay and angular deflection of a neutrino relative to a photon for a modified dispersion relation in a static halo.
We apply these expressions to a simple contact-interaction model in which the shift in the squared neutrino mass and a flavor-independent vector potential are both proportional to the local dark matter density.
Expanding to leading order, we evaluate the resulting delays and deflections for the Milky Way halo.
Beyond leading order, we also show that a massless neutrino and antineutrino emitted simultaneously and detected at the same energy can arrive at different times, as opposite vector potentials bend them along unequal paths.
\end{abstract}

\begin{keyword}
Supernova neutrinos \sep Dark matter \sep Neutrino dispersion
\sep Time of flight \sep Refraction
\end{keyword}
\end{frontmatter}

\section{Introduction}
\label{sec:introduction}

Neutrinos from core-collapse supernovae in the Milky Way and its satellites can travel tens of kiloparsecs to Earth.
Over such distances, a nonzero neutrino mass can produce measurable energy-dependent delays.
For SN~1987A~\cite{Hirata1987,Bionta1987} in the Large Magellanic Cloud, the arrival times and energies of the detected neutrinos constrained both the emission history of the burst and the neutrino mass~\cite{LoredoLamb2002,SN1987AAntineutrinoAnalysis2009,Pagliaroli2010}.
A future Galactic supernova could yield a much larger neutrino sample than SN~1987A and would thereby improve the sensitivity to supernova time delays~\cite{SupernovaMassLikelihood2005,Pompa2022,DentonKini2025}.

The medium through which the neutrinos propagate can also affect their travel times.
In ordinary matter, coherent forward scattering modifies the neutrino dispersion relation through the in-medium self-energy~\cite{Wolfenstein1978,ForwardIndex1992,NotzoldRaffelt1988,MediumNeutrinoSelfEnergy1989}, and interactions with dark matter (DM) can induce analogous effects~\cite{CapozziShoemakerVecchi2018,GeneralDMPotentials2023,ClassicalVectorDispersion2022}.
For example, forward scattering on light bosonic DM mediated by a fermion can shift the effective neutrino mass~\cite{ChoiChunKim2020,ChoiChunKimDispersion2020,SmirnovValera2021,SenSmirnov2024}, and an increase in the mass can delay the signal by reducing the group speed at fixed energy.
When the squared mass increases in proportion to the local DM density, the leading delay from this mass shift is proportional to the DM density integrated along the line of sight~\cite{GeKongSmirnov2024,PompaSen2026}.

A DM-induced vector potential~\cite{CapozziShoemakerVecchi2018,GeneralDMPotentials2023} can also bend a neutrino's trajectory through its transverse gradient and delay its arrival even when the local group speed is unity.
References~\cite{FiorentiniMezzorani1989,GrifolsMassoPeris1994} used the arrival-time spread of SN~1987A neutrinos to constrain long-range interactions with Galactic DM.
Analogous path-bending delays for supernova neutrinos can also arise from transverse modes of ultralight gauge-field DM~\cite{VisinelliYanagidaZantedeschi2024}, or from the Galactic magnetic field if neutrinos carry a millicharge~\cite{MillichargeSupernovaTiming2026}.

In this paper, we develop a unified framework to evaluate time delays and angular deflections of supernova neutrinos whose dispersion relation is modified by a dark medium.
To treat changes in speed and in path length within the same calculation, we use Hamiltonian ray optics~\cite{Perlick2000}, which has been applied to light deflection in dispersive media~\cite{Tsupko2021} and to Shapiro delays for modified dispersion relations~\cite{Laanemets2022}.
The eikonal at Earth determines both the travel time and the arrival direction.
Comparing the neutrino eikonal with that of a photon emitted at the same event gives general expressions for the time delay and angular deflection.

We then apply this framework to a contact-interaction model in which the local DM density shifts the squared neutrino mass and generates a vector potential, and we evaluate both effects for a spherical Einasto profile of the Milky Way halo~\cite{Ou2024}.
We expand the neutrino eikonal in the ratios of the mass scales and the vector potential to the conserved energy.
The leading delays from the vacuum mass, the density-dependent mass term and the increase in path length due to the vector potential all scale as the inverse square of the neutrino energy, but depend differently on the supernova position.
The leading vector deflection varies inversely with energy and remains subarcsecond for sources within the Milky Way halo, well below DUNE's forecast pointing resolution of several degrees~\cite{DUNEPointing2025}.

Under charge conjugation, the effective squared mass is unchanged whereas the vector potential reverses sign in medium~\cite{MediumNeutrinoSelfEnergy1989}, so neutrinos and antineutrinos experience opposite potentials in the halo.
For an equal-mass pair emitted simultaneously and detected at the same energy, the common leading delay cancels, leaving an arrival-time difference at cubic order in the expansion.
The vector potential bends the two trajectories in opposite directions relative to the photon. The resulting difference in path lengths contributes at cubic order and can change sign with the supernova position.

The remainder of this paper is organized as follows.
Using Hamiltonian ray optics, Section~\ref{sec:propagation} derives the travel time and arrival direction from the worldline action for a general isotropic dispersion relation.
In Section~\ref{sec:contact}, we present the delays and deflections in the Einasto halo and the neutrino--antineutrino arrival-time difference.
Section~\ref{sec:implications} discusses the observational implications, and Section~\ref{sec:conclusion} summarizes our conclusions.
\ref{app:derivation} derives the results of Section~\ref{sec:contact}, including the leading gravitational deflection.
\section{Hamiltonian ray optics in a dark medium}
\label{sec:propagation}

In this section, we use Hamiltonian ray optics to describe the propagation of supernova neutrinos through a static DM halo, where coherent forward scattering modifies the neutrino dispersion relation.
We assume that the halo is optically thin to incoherent neutrino--DM scattering and therefore neglect the associated attenuation and delays~\cite{NievesSahu2019,MultimessengerNeutrinoEchoes2019,DMEcho2023,OpticallyThinEchoes2023}.
Within this framework, the neutrino time delay and angular deflection relative to a photon can be expressed directly in terms of the eikonal.
Throughout this paper, we use natural units and the metric signature $(+,-,-,-)$.

We work in a static background described by the metric in isotropic coordinates,
\begin{equation}
 ds^2=A(\vect x)\,dt^2-B(\vect x)\,d\vect x^2,
 \label{eq:local}
\end{equation}
where, in the weak-field limit, $A=1+2\Phi$ and $B=1-2\Phi$ to first order in the Newtonian potential $\Phi$.

To describe ray propagation in a dark medium, we adopt the phase-space formulation of Hamiltonian ray optics~\cite{Perlick2000}, governed by the action
\begin{equation}
 S[x,p]=\int\!\left[p_\mu\dot x^\mu
                   -\mathcal H(x,p)\right]d\lambda ,
 \label{eq:action}
\end{equation}
where a dot denotes differentiation with respect to the worldline parameter $\lambda$ and $p_\mu=(\mathcal E,-\vect P)$ is the canonical four-momentum.
A static observer measures the local energy $\omega$ and momentum $\vect k$,
\begin{equation}
 \omega=\frac{\mathcal E}{\sqrt A},\qquad
 \vect k=\frac{\vect P}{\sqrt B},\qquad k=|\vect k|.
 \label{eq:local-momentum}
\end{equation}
At Earth, the measured energy is
\begin{equation}
 E\equiv\frac{\mathcal E}{\sqrt{A_\oplus}},
 \label{eq:observed-energy}
\end{equation}
where $A_\oplus$ denotes the value of $A$ at Earth.

Varying $S$ with respect to $x^\mu$ and $p_\mu$ at fixed spacetime endpoints yields Hamilton's equations,
\begin{equation}
 \dot x^\mu=\frac{\partial\mathcal H}{\partial p_\mu},\qquad
 \dot p_\mu=-\frac{\partial\mathcal H}{\partial x^\mu}.
 \label{eq:EoM}
\end{equation}
Since these equations imply $d\mathcal H/d\lambda=0$, the dispersion relation $\mathcal H(x,p)=0$ imposed at emission holds along the ray.
Moreover, because the background is static ($\partial\mathcal H/\partial t=0$), the canonical energy $\mathcal E$ is conserved.

For a free particle of mass~$m$, the dispersion relation takes the form
\begin{equation}
 \mathcal H_{\rm free}(x,p)
 =\frac{1}{2}\left(g^{\mu\nu}p_\mu p_\nu-m^2\right)
 =\frac{1}{2}\left(\omega^2-k^2-m^2\right)=0.
 \label{eq:free-hamiltonian}
\end{equation}
Photons obey Eq.~\eqref{eq:free-hamiltonian} with $m=0$, as we neglect refraction by interstellar baryons and leptons.
For neutrinos interacting with DM, we allow a general isotropic dispersion relation $\mathcal H_\nu(\vect x,\omega,k)=0$ in the halo rest frame.

We now consider a neutrino and a photon emitted simultaneously by a supernova and received by the same static observer at Earth.
For either ray, let $t_\oplus$ denote the coordinate travel time from the supernova to Earth.
\begin{figure}
 \centering
 \setlength{\abovecaptionskip}{3pt}
 \includegraphics[width=\linewidth,trim=6bp 7bp 14bp 18bp,clip]{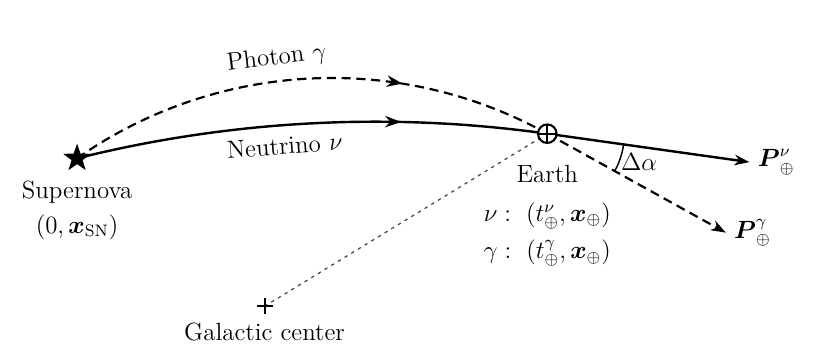}
 \caption{Neutrino (solid) and photon (dashed) trajectories from the common emission event $(0,\vect x_{\rm SN})$ to Earth at $\vect x_\oplus$, with exaggerated deflections; the cross marks the Galactic center.
The neutrino and photon reach Earth at coordinate times $t_\oplus^\nu$ and $t_\oplus^\gamma$, respectively.
The angular deflection $\Delta\alpha$ is the angle between their momenta $\vect P_\oplus^\nu$ and $\vect P_\oplus^\gamma$ at Earth.
The authors prepared the schematic in PowerPoint and used GPT-6.3 Astra~(OpenAI) to assist with its implementation in TikZ.}
 \label{fig:arrival-geometry}
\end{figure}
Figure~\ref{fig:arrival-geometry} shows the trajectories of the
neutrino and photon from the supernova at $\vect x_{\rm SN}$ to Earth
at $\vect x_\oplus$.
For emission at $t=0$, the neutrino arrives at coordinate time $t_\oplus^\nu$ with momentum $\vect P_\oplus^\nu$, while the photon arrives at coordinate time $t_\oplus^\gamma$ with momentum $\vect P_\oplus^\gamma$.
The neutrino time delay relative to the photon, measured by a clock at Earth, is defined by
\begin{equation}
 \Delta t(E)\equiv\sqrt{A_\oplus}\,
 (t_\oplus^\nu-t_\oplus^\gamma).
\end{equation}
For an isotropic dispersion relation, the group velocity is parallel to the momentum.
We therefore define the angular deflection $\Delta\alpha$ as the angle between the two momenta at Earth:
\begin{equation}
 \Delta\alpha=\arctan\frac{|\vect P_\oplus^\gamma\times\vect P_\oplus^\nu|}
                              {\vect P_\oplus^\gamma\cdot\vect P_\oplus^\nu}.
 \label{eq:arrival-angle}
\end{equation}

To derive both observables, we evaluate the action along each ray.
Since $\mathcal H=0$, the action reduces to $S_\oplus=\int_{\rm SN}^{\oplus}p_\mu\,dx^\mu$.
With the emission event fixed, only the endpoint term at Earth contributes to the variation of the action,
\begin{equation}
 dS_\oplus=\left.p_\mu\,dx^\mu\right|_\oplus
          =\mathcal E\,dt_\oplus-\vect P_\oplus\cdot d\vect x_\oplus .
 \label{eq:endpoint-variation}
\end{equation}
We define the eikonal $\mathcal W$ by
\begin{equation}
 \mathcal E\,\mathcal W(\mathcal E,\vect x_\oplus)\equiv\mathcal E t_\oplus-S_\oplus .
 \label{eq:stationary-phase}
\end{equation}
Taking the differential and using Eq.~\eqref{eq:endpoint-variation} yields
\begin{equation}
 \begin{aligned}
 d(\mathcal E\,\mathcal W)
  &=t_\oplus\,d\mathcal E+\mathcal E\,dt_\oplus-dS_\oplus\\
  &=t_\oplus\,d\mathcal E+\vect P_\oplus\cdot d\vect x_\oplus .
 \end{aligned}
 \label{eq:characteristic-differential}
\end{equation}

\begin{samepage}
With the emission event fixed, we can vary $\mathcal E$ and
$\vect x_\oplus$ independently. Equation~\eqref{eq:characteristic-differential}
then gives the coordinate travel time and the momentum at Earth,
\[
 t_\oplus=\frac{\partial(\mathcal E\,\mathcal W)}{\partial\mathcal E},
 \qquad
 \vect P_\oplus=\mathcal E(\nabla\mathcal W)_\oplus .
\]
\end{samepage}
Note that the photon eikonal $\mathcal W_\gamma$ is independent of $\mathcal E$, so $t_\oplus^\gamma=\mathcal W_\gamma$ at any energy.
Then by writing $\delta\mathcal W\equiv\mathcal W_\nu-\mathcal W_\gamma$ for the difference between the neutrino and photon eikonals, we obtain
\begin{equation}
 \Delta t(E)=\sqrt{A_\oplus}\,
   \left.\frac{\partial(\mathcal E\,\delta\mathcal W)}{\partial\mathcal E}\right|_\oplus .
 \label{eq:phase-time-exact}
\end{equation}

For the angular deflection $\Delta\alpha$, we denote differentiation along
the photon momentum by $\partial_{\parallel\gamma}$ and along the transverse
component of the neutrino momentum by $\partial_{\perp\gamma}$.
Combining Eq.~\eqref{eq:arrival-angle} and Eq.~\eqref{eq:characteristic-differential} gives
\begin{equation}
 \tan\Delta\alpha
 =\left.\frac{|\partial_{\perp\gamma}\mathcal W_\nu|}
              {\partial_{\parallel\gamma}\mathcal W_\nu}\right|_\oplus
 =\left.\frac{|\partial_{\perp\gamma}\delta\mathcal W|}
              {n_\gamma+\partial_{\parallel\gamma}\delta\mathcal W}\right|_\oplus .
 \label{eq:phase-angle}
\end{equation}
In the second equality, we have used
$\mathcal W_\nu=\mathcal W_\gamma+\delta\mathcal W$.
Since $\nabla\mathcal W_\gamma$ is tangent to the photon ray,
$\partial_{\perp\gamma}\mathcal W_\gamma=0$, and the photon
eikonal contributes only to the denominator.
Using $k=\omega$ for a photon, we obtain from
Eq.~\eqref{eq:local-momentum} and Eq.~\eqref{eq:characteristic-differential}
\[
 \partial_{\parallel\gamma}\mathcal W_\gamma
 =|\nabla\mathcal W_\gamma|
 =\frac{|\vect P|}{\mathcal E}
 =\sqrt{\frac{B}{A}}\equiv n_\gamma ,
\]
where $n_\gamma$ is the photon refractive index in isotropic coordinates.
\section{Time delays and angular deflections in the Galactic halo}
\label{sec:contact}

In this section, we evaluate the leading contributions to the time delays and angular deflections of supernova neutrinos propagating through the Milky Way halo in a simple contact-interaction model.

\subsection{Modified dispersion relation in a dark medium}
We adopt the spherical Einasto profile fitted from the Milky Way halo~\cite{Ou2024},
\begin{equation}
 \rho(r)=\frac{M_h}{4\pi r_h^3}\exp[-(r/r_h)^\eta],\qquad
 f(r)=\frac{\rho(r)}{\rho(R_\oplus)} ,
 \label{eq:halo}
\end{equation}
where $\rho(r)$ is the DM energy density at Galactocentric radius $r$ and $f(r)$ is the density normalized to its value at Earth.
We use the halo parameter $M_h=6.2\times10^{10}M_\odot$, the scale radius $r_h=3.86\,\text{kpc}$ and the shape parameter $\eta=0.91$~\cite{Ou2024}, while the distance from Earth to the Galactic center is $R_\oplus=8.178\,\text{kpc}$~\cite{GRAVITY2019}.
For the gravitational potential, we use the DM halo alone,
\begin{equation}
 \Phi(r)=-4\pi G_{\rm N}
 \left[\frac{1}{r}\int_0^r r'^2\rho(r')\,dr'
             +\int_r^\infty r'\rho(r')\,dr'\right],\qquad \Phi(\infty)=0,
 \label{eq:halo-potential}
\end{equation}
while we do not consider the Galactic bulge and disk, which contribute little compared with dark medium effects.

For a neutrino of vacuum mass $m_0$, we write the local dispersion relation in the contact limit as
\begin{equation}
\mathcal H_\nu = \frac{1}{2}[(\omega-V_\oplus f)^2-k^2-m_0^2-\mu_\oplus^2 f]=0,
 \label{eq:model}
\end{equation}
where $\mu_\oplus^2$ and $V_\oplus$ are the squared-mass shift and vector potential at Earth, respectively.
We take both to be independent of energy.
We assume Dirac neutrinos whose left- and right-handed components couple equally to the vector potential~\cite{HuangRodejohann2023}.
Therefore, for antineutrinos, only $V_\oplus$ changes sign in Eq.~\eqref{eq:model}~\cite{MediumNeutrinoSelfEnergy1989}.
We also take the potential to be common to all three active flavors, so that the potential does not have additional constraints from oscillation experiments~\cite{FarzanPalomaresRuiz2019,IceCubeLorentz2018}.
For neutrinos, the local group speed is
\begin{equation}
 v\equiv\frac{\partial\omega}{\partial k}
 =\frac{k}{\omega-V_\oplus f}
 =\sqrt{1-\frac{m_0^2+\mu_\oplus^2 f}{(\omega-V_\oplus f)^2}} .
 \label{eq:speed}
\end{equation}
Nonzero values of $m_0^2$ and $\mu_\oplus^2$ both delay the neutrino by reducing its local group speed.
When $m_0^2=\mu_\oplus^2=0$, however, we have $v=1$ for any $V_\oplus$.
Even in this case, a vector potential can still bend the trajectory, increasing the path length and delaying the neutrino.

The KATRIN Collaboration reported an upper limit on the neutrino mass $m_\nu<0.45\,\text{eV}$ at 90\% confidence~\cite{KATRIN2025}, which corresponds to the mass at Earth $\sqrt{m_0^2+\mu_\oplus^2}$.
In a separate fit to the first KATRIN data set with the vector potential alone, Ref.~\cite{HuangRodejohann2023} obtained $-1.4\,\text{eV}<V_\oplus<0.6\,\text{eV}$ at $2\sigma$ in our sign convention.
Therefore, we adopt the following reference values,
\begin{equation}
 m_0^2=\mu_\oplus^2=0.1\,\text{eV}^2,\qquad
 V_\oplus=-1\,\text{eV},\qquad E=10\,\text{MeV}.
 \label{eq:references}
\end{equation}
The effective neutrino mass and the vector potential at Earth are then within the respective bounds from KATRIN data.

\subsection{Time delays and angular deflections}
From Eq.~\eqref{eq:phase-time-exact} and Eq.~\eqref{eq:phase-angle}, we derive the following approximations for the time delays and angular deflections by expanding the neutrino eikonal in inverse powers of the conserved energy (see details in \ref{app:derivation}).
To leading order, the time delay is
\begin{equation}
 \Delta t(E)\simeq\Delta t_m(E)+\Delta t_\mu(E)+\Delta t_V(E),
 \label{eq:delay-sum}
\end{equation}
where $\Delta t_m$, $\Delta t_\mu$ and $\Delta t_V$ denote the contributions from $m_0^2$, $\mu_\oplus^2$ and $V_\oplus$, respectively, given by
\begin{equation}\label{eq:timing-responses}
 \Delta t_m \simeq \frac{m_0^2D}{2E^2},\qquad
 \Delta t_\mu \simeq \frac{\mu_\oplus^2 C_{1,D}}{2E^2},\qquad
 \Delta t_V \simeq \frac{V_\oplus^2 G_D}{2E^2}.
\end{equation}
Here $D=|\vect x_\oplus-\vect x_{\rm SN}|$ denotes the distance between Earth and the supernova along the straight path.
For $\Delta t_\mu$, we use $C_{1,D}\equiv C_1(D)$, where
\begin{equation}
 C_1(s)\equiv\int_0^s f(\vect x_0(u))\,du.
 \label{eq:density-integral}
\end{equation}
Here $\vect x_0(u)$ denotes the point at a distance $u$ from the supernova along the straight path to Earth, with $0\leq u\leq s\leq D$.
The delay $\Delta t_\mu$ reproduces the result obtained in Refs.~\cite{GeKongSmirnov2024,PompaSen2026} for a density-dependent squared mass.
For $\Delta t_V$, we use $G_D\equiv G(D)$, with
\begin{equation}
 G(s)\equiv\int_0^s g(u)^2\,du,
 \label{eq:bending-integral}
\end{equation}
where
\begin{equation}
 g(s)\equiv\partial_\perp C_1(s)
 =\int_0^s\frac{u}{s}\,(\partial_\perp f)(\vect x_0(u))\,du.
 \label{eq:density-integral-gradient}
\end{equation}
Here $\partial_\perp$ denotes differentiation along the unit normal $\hat{\vect n}$ to the straight path.

Using the reference values in Eq.~\eqref{eq:references},
we express the three delays as
\begin{align*}
 \Delta t_m &\simeq 0.515\,\text{ms}
    \left(\frac{10\,\text{MeV}}{E}\right)^2
    \left(\frac{m_0^2}{0.1\,\text{eV}^2}\right)
    \left(\frac{D}{10\,\text{kpc}}\right),\\
 \Delta t_\mu &\simeq T_\mu(\vect x_{\rm SN})
    \left(\frac{10\,\text{MeV}}{E}\right)^2
    \left(\frac{\mu_\oplus^2}{0.1\,\text{eV}^2}\right),\\
 \Delta t_V &\simeq T_V(\vect x_{\rm SN})
    \left(\frac{10\,\text{MeV}}{E}\right)^2
    \left(\frac{V_\oplus}{-1\,\text{eV}}\right)^2 .
\end{align*}
Here $T_\mu(\vect x_{\rm SN})$ and $T_V(\vect x_{\rm SN})$ denote the delays of a $10\,\text{MeV}$ neutrino due to $\mu_\oplus^2=0.1\,\text{eV}^2$ and $V_\oplus=-1\,\text{eV}$, respectively.

\begin{figure}
 \centering
 \setlength{\abovecaptionskip}{3pt}
 \includegraphics[width=\linewidth,trim=6bp 7bp 20bp 3bp,clip]{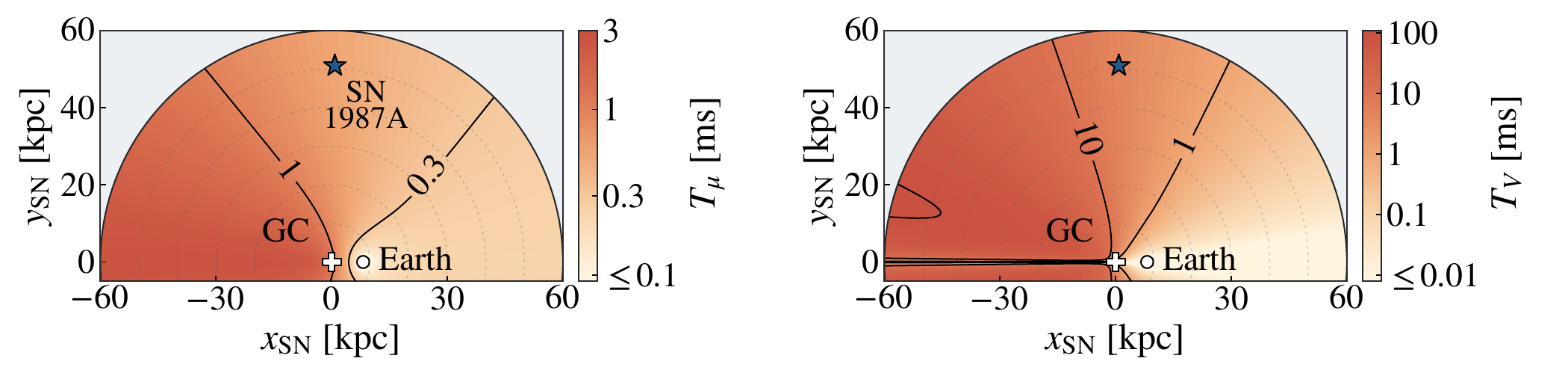}
 \caption{Time delays of a $10\,\text{MeV}$ neutrino relative to a photon as functions of the supernova position.
 The left panel shows $T_\mu$ for a squared-mass shift $\mu_\oplus^2=0.1\,\text{eV}^2$ and the right panel shows $T_V$ for a vector potential $V_\oplus=-1\,\text{eV}$.
The white cross, white circle and star mark the Galactic center (GC), Earth and SN~1987A, respectively.
Both color scales are logarithmic.}
 \label{fig:timing}
\end{figure}

\begin{figure}[!htb]
 \centering
 \setlength{\abovecaptionskip}{3pt}
 \includegraphics[width=\linewidth,trim=6bp 7bp 20bp 3bp,clip]{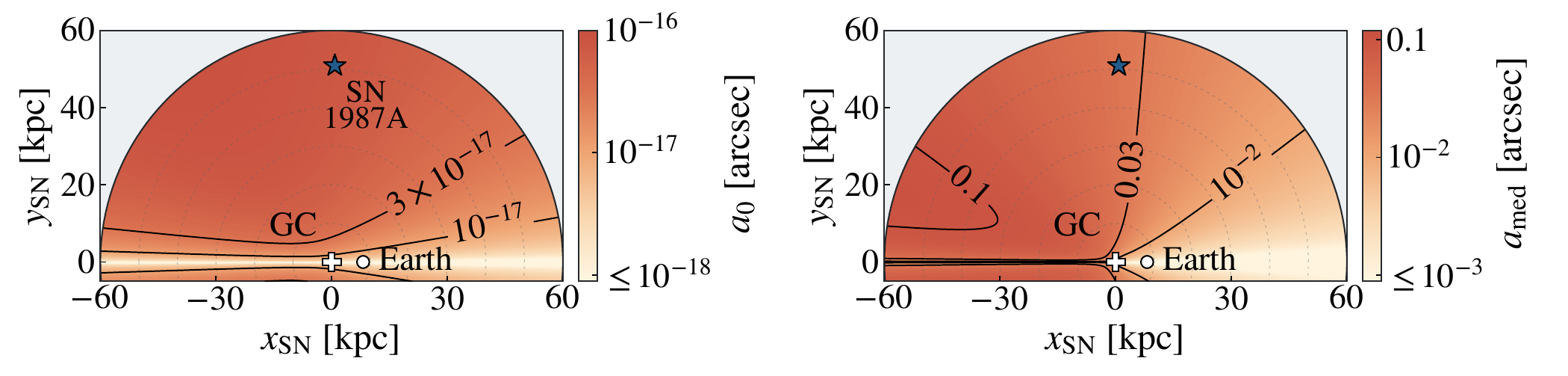}
 \caption{Angular deflections of a $10\,\text{MeV}$ neutrino relative to a photon as functions of the supernova position.
The coordinates and symbols are the same as in Fig.~\ref{fig:timing}.
 The left panel shows the difference $a_0$ in their gravitational deflections for $m_0^2=0.1\,\text{eV}^2$.
The right panel shows the much larger deflection $a_{\rm med}$ due to the vector potential $|V_\oplus|=1\,\text{eV}$.
Both color scales are logarithmic.}
 \label{fig:angular}
\end{figure}

For Figs.~\ref{fig:timing}--\ref{fig:charge}, we sample the supernova positions on a $0.1\,\text{kpc}$ grid.
We evaluate the line-of-sight integrals analytically for radial paths and by 192-point Gauss--Legendre quadrature for all other paths.
We used GPT-6 Astra and GPT-6.3 Astra~(OpenAI) to help write and revise the Python code that plots the results with Matplotlib.

Figure~\ref{fig:timing} shows $T_\mu$ and $T_V$ as functions of the supernova position $(x_{\rm SN},y_{\rm SN})$ in the plane of the supernova, Earth and the Galactic center.
We place the Galactic center at the origin and Earth at $(R_\oplus,0)$.
For SN~1987A, we use its measured sky position~\cite{Tegkelidis2025} and a distance of $51.4\,\text{kpc}$~\cite{Panagia2005}.
The largest delays in both panels generally occur for supernovae on the opposite side of the Galactic center from Earth ($x_{\rm SN}<0$), and the path through the Galactic center maximizes the integrated DM density and hence $T_\mu$.
For $T_V$, by contrast, the delay vanishes along $y_{\rm SN}=0$ due to the spherical symmetry of the halo, although this narrow minimum is unresolved in the right panel.

We also obtain the leading angular deflection for each effect separately,
\begin{equation}
\label{eq:angular-responses}
\begin{split}
    \Delta\alpha_m &\simeq \frac{m_0^2}{E^2}
    \left|\int_0^D\frac{s}{D}\,(\partial_\perp\Phi)(\vect x_0(s))\,ds\right|,\\
 \Delta\alpha_\mu &\simeq \frac{\mu_\oplus^2|g_D|}{2E^2},\\
 \Delta\alpha_V &\simeq \frac{|V_\oplus g_D|}{E},
\end{split}
\end{equation}
where $g_D\equiv g(D)$ is obtained from Eq.~\eqref{eq:density-integral-gradient}.
Using the reference values in Eq.~\eqref{eq:references},
we express the three angular deflections as
\begin{equation}
\begin{split}
     \Delta\alpha_m &\simeq a_0(\vect x_{\rm SN})
    \left(\frac{10\,\text{MeV}}{E}\right)^2
    \left(\frac{m_0^2}{0.1\,\text{eV}^2}\right),\\
 \Delta\alpha_\mu &\simeq \frac{a_{\rm med}(\vect x_{\rm SN})}{2\times10^8}
    \left(\frac{10\,\text{MeV}}{E}\right)^2
    \left(\frac{\mu_\oplus^2}{0.1\,\text{eV}^2}\right),\\
 \Delta\alpha_V &\simeq a_{\rm med}(\vect x_{\rm SN})
    \left(\frac{10\,\text{MeV}}{E}\right)
    \left(\frac{|V_\oplus|}{1\,\text{eV}}\right).
\end{split}
\label{eq:angular-responses-reference}
\end{equation}
Here $a_0(\vect x_{\rm SN})$ and $a_{\rm med}(\vect x_{\rm SN})$ denote the angular deflections of a $10\,\text{MeV}$ neutrino due to the vacuum mass ($m_0^2=0.1\,\text{eV}^2$) and the vector potential ($|V_\oplus|=1\,\text{eV}$), respectively.

Figure~\ref{fig:angular} shows $a_0$ and $a_{\rm med}$ as functions of the source position $(x_{\rm SN},y_{\rm SN})$ in the same plane as Fig.~\ref{fig:timing}.
Since $\Delta\alpha_\mu$ and $\Delta\alpha_V$ are both proportional to $|g_D|$, they have the same dependence on the supernova position.
At leading order, the vector potential bends neutrinos and antineutrinos in opposite directions by the same angle $\Delta\alpha_V$.
For the reference values in Eq.~\eqref{eq:references}, both $\Delta\alpha_m$ and $\Delta\alpha_\mu$ are much smaller than $\Delta\alpha_V$.

\subsection{Neutrino--antineutrino arrival-time difference}
We now consider the arrival-time difference between a neutrino and an antineutrino emitted simultaneously and detected at the same energy $E$.
We assume that neutrinos and antineutrinos have the same mass and experience vector potentials of equal magnitude, so the leading contributions in Eq.~\eqref{eq:timing-responses} cancel in the arrival-time difference.
The first nonvanishing contribution arises at cubic order, giving
\begin{equation}
 \begin{aligned}
 \delta t_{\nu\bar\nu}(E)
   &\equiv \Delta t_\nu(E)-\Delta t_{\bar\nu}(E)\\
   &\simeq \frac{2V_\oplus}{E^3}
      \left[m_0^2 C_{1,D}+\mu_\oplus^2(C_{2,D}+G_D)
                +V_\oplus^2 J\right],
 \end{aligned}
 \label{eq:charge-compact}
\end{equation}
where $C_{1,D}=C_1(D)$, $G_D=G(D)$,
$C_{2,D}=\int_0^D f(\vect x_0(s))^2\,ds$ and
\begin{equation}
 J=\int_0^D\bigl[f(\vect x_0(s))\,g(s)^2
      +g(s)\,\partial_\perp G(s)\bigr]\,ds .
 \label{eq:cubic-geometry}
\end{equation}

\begin{figure}[!htb]
 \centering
 \includegraphics[width=0.8\linewidth]{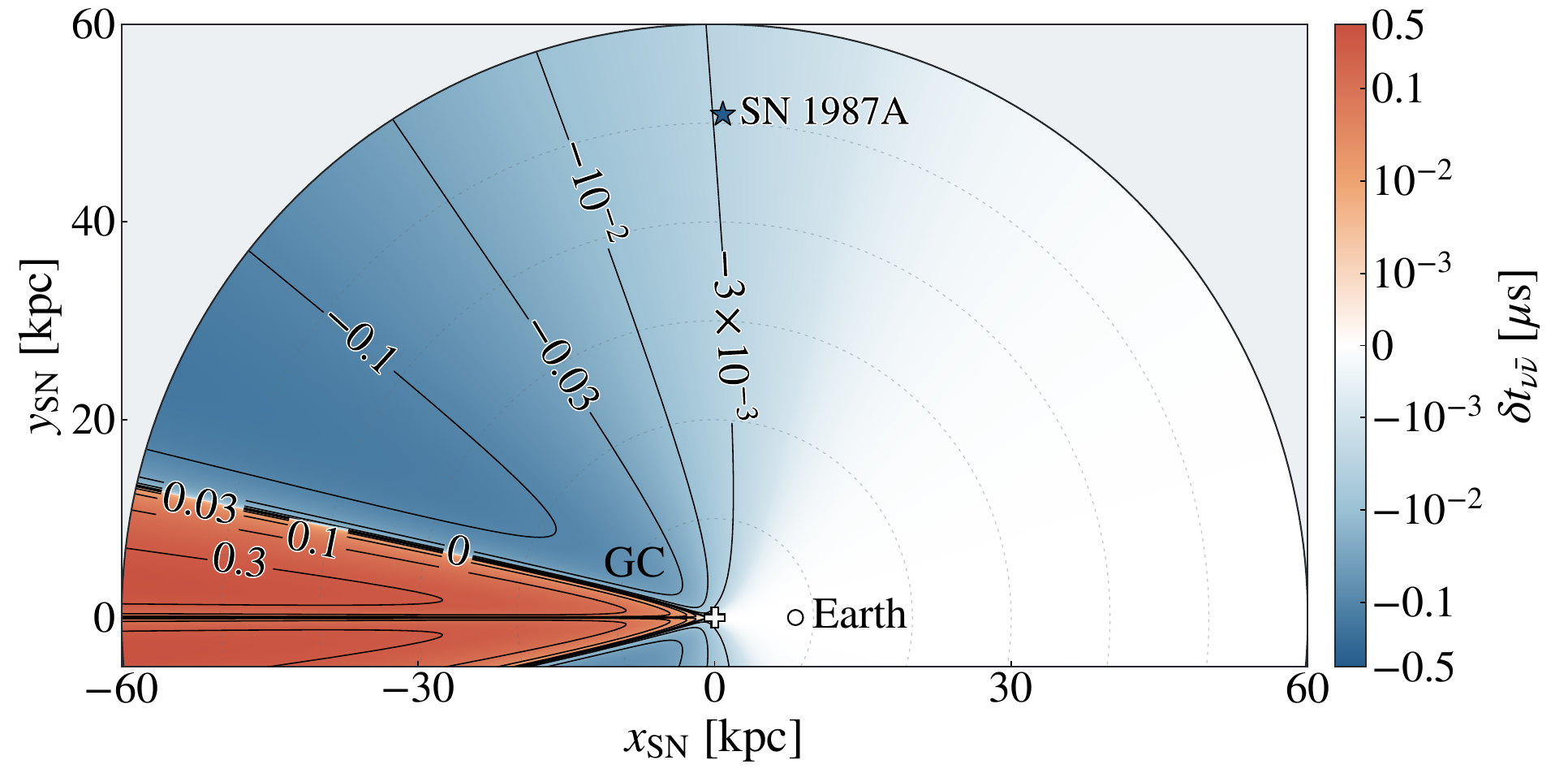}
 \caption{Arrival-time difference $\delta t_{\nu\bar\nu}=\Delta t_\nu-\Delta t_{\bar\nu}$ as a function of the supernova position.
The coordinates and symbols are the same as in Fig.~\ref{fig:timing}.
 A neutrino and an antineutrino are emitted simultaneously and detected at the same energy of $10\,\text{MeV}$, with $m_0^2=\mu_\oplus^2=0$ and $V_\oplus=-1\,\text{eV}$.
The neutrino arrives first in the blue region and the antineutrino in the red region.
The color scale is linear for $|\delta t_{\nu\bar\nu}|\leq1\,\text{ns}$ and logarithmic elsewhere.}
 \label{fig:charge}
\end{figure}

For the reference values in Eq.~\eqref{eq:references}, the mixed terms proportional to $m_0^2V_\oplus$ and $\mu_\oplus^2V_\oplus$ together contribute less than $10\,\text{ns}$ in magnitude for all source positions considered.
To isolate the contribution proportional to $V_\oplus^3$, Fig.~\ref{fig:charge} shows $\delta t_{\nu\bar\nu}$ as a function of the supernova position for $V_\oplus=-1\,\text{eV}$ and $E=10\,\text{MeV}$, with $m_0^2=\mu_\oplus^2=0$.
It ranges from $-0.16\,\mu\text{s}$ to $+0.42\,\mu\text{s}$, with the largest positive values occurring for trajectories passing close to the Galactic center.
Since both particles have $v=1$, their arrival-time difference originates from the difference in path length alone.

\section{Observational implications}
\label{sec:implications}

In this section, we discuss how supernova neutrino observations can constrain $\mu_\oplus^2$ and $V_\oplus$ in the contact-interaction model.

The propagation delay $\Delta t(E)$ can be constrained through its energy dependence.
Since lower-energy neutrinos are delayed more, neutrinos emitted simultaneously at different energies arrive at different times~\cite{GeKongSmirnov2024}.
In vacuum, this difference in arrival times is proportional to the squared neutrino mass.
The neutrino mass can therefore be constrained without observing a photon emitted at the same time.
In an actual burst, neutrinos are emitted over a finite time interval, so time-of-flight analyses fit the observed arrival times and energies to a model of the emission history~\cite{LoredoLamb2002,Pagliaroli2010,Pompa2022,ParkerWurm2024}.

Combining the time delays at leading order in Eq.~\eqref{eq:timing-responses} gives
\begin{equation}
 \Delta t(E) \simeq \frac{m_{\rm fit}^2 D}{2E^2},
 \qquad
 m_{\rm fit}^2 \equiv m_0^2 + \mu_\oplus^2 \frac{C_{1,D}}{D}
                            + V_\oplus^2 \frac{G_D}{D}.
 \label{eq:effective-mass}
\end{equation}
Here, the predicted arrival-time distribution is identical to that for vacuum propagation with squared mass $m_{\rm fit}^2$, so a vacuum time-of-flight upper limit $m_{\rm lim}$ implies $m_{\rm fit} < m_{\rm lim}$.
If $\mu_\oplus^2 \ge 0$, this gives the conservative limits
\begin{equation}
 m_0 < m_{\rm lim},
 \qquad
 \mu_\oplus^2 < m_{\rm lim}^2 \frac{D}{C_{1,D}},
 \qquad
 |V_\oplus| < m_{\rm lim}\sqrt{\frac{D}{G_D}}.
 \label{eq:timing-limit}
\end{equation}
The limits on the two medium parameters depend on the supernova position through the ratios $D/C_{1,D}$ and $D/G_D$.
Both ratios can be less than unity for sources on the opposite side of the Galactic center from Earth, tightening the corresponding limits.

For SN~1987A, Ref.~\cite{Pagliaroli2010} obtained $m_{\rm lim} = 5.8\,\text{eV}$ at 95\% confidence assuming $D = 50\,\text{kpc}$.
Along this line of sight, we find $C_{1,D} \simeq 10.5\,\text{kpc}$ and $G_D \simeq 8.6\,\text{kpc}$.
Equation~\eqref{eq:timing-limit} then gives $\mu_\oplus^2 \lesssim 160\,\text{eV}^2$ and $|V_\oplus| \lesssim 14\,\text{eV}$, both weaker than the KATRIN bounds of Section~\ref{sec:contact}.
A future Galactic supernova at $10\,\text{kpc}$ could substantially tighten these limits.
At DUNE, the projected 95\% confidence mass limits are $2.0\,\text{eV}$ for normal ordering and $0.9\,\text{eV}$ for inverted ordering~\cite{Pompa2022}.
If the supernova forms a black hole, the abrupt termination of neutrino emission could allow a JUNO-like detector to reach a mass sensitivity of $0.39\,\text{eV}$ at 95\% confidence~\cite{ParkerWurm2024}.

At leading order, the arrival times from a single supernova burst constrain only the combination of parameters in Eq.~\eqref{eq:effective-mass}.
Since the two medium contributions depend differently on the source position, observations of multiple supernovae could break this degeneracy~\cite{GeKongSmirnov2024,VisinelliYanagidaZantedeschi2024}.
Taking the difference between the values of $m_{\rm fit}^2$ inferred from two bursts eliminates the common vacuum contribution $m_0^2$ and gives one relation between $\mu_\oplus^2$ and $V_\oplus^2$.
A third burst could provide a second independent relation and help distinguish the three contributions.
In practice, however, Galactic core-collapse supernovae occur only a few times per century~\cite{Rozwadowska2021}, and separating the three contributions also requires reliable estimates of the supernova distances and the Galactic DM distribution.

The angular deflection could provide an additional observable for a single burst.
From Eq.~\eqref{eq:angular-responses-reference}, the vector potential gives the dominant contribution to the angular deflection for the reference values in Eq.~\eqref{eq:references}, so a large deflection angle from supernova neutrinos could indicate a vector potential from the dark medium.
Yet even this contribution reaches only $0.11\,\text{arcsec}$ in Fig.~\ref{fig:angular}, well below DUNE's forecast pointing resolution of several degrees~\cite{DUNEPointing2025}.

The neutrino--antineutrino arrival-time difference in Eq.~\eqref{eq:charge-compact} could also provide information about the vector potential, including the sign of $V_\oplus$.
Although the arrival-time differences shown in Fig.~\ref{fig:charge} are submicrosecond at $10\,\text{MeV}$ and too small to resolve directly, the cubic contribution scales as $E^{-3}$ and thus grows more rapidly toward lower energies than the leading $E^{-2}$ delay.
Since it has opposite signs for neutrinos and antineutrinos, it increases the propagation-induced arrival-time spread for one and decreases it for the other.
With a reliable model of neutrino and antineutrino emission, a joint analysis of their arrival times and energies could therefore provide an additional probe of the vector potential.
\section{Conclusions}
\label{sec:conclusion}

We have used Hamiltonian ray optics to derive the time delay and angular deflection of a supernova neutrino relative to a photon in a static DM halo.
In the contact-interaction model, the density-dependent shift in the squared neutrino mass reduces the local group speed, whereas a transverse gradient of the vector potential bends the trajectory and increases the path length even when the local group speed is unity.
Both medium delays share the same $E^{-2}$ dependence as the vacuum mass delay, allowing time-of-flight mass limits to constrain a flavor-independent vector potential even when the angular deflection is far below detector pointing resolution.

Applying these results to the Milky Way Einasto profile, we find that the SN~1987A time-of-flight limit yields bounds on $\mu_\oplus^2$ and $|V_\oplus|$ that remain weaker than laboratory KATRIN constraints.
For a future Galactic supernova, however, improved time-of-flight mass limits at next-generation detectors such as DUNE and JUNO, combined with paths through the inner halo, could substantially tighten the constraints on both parameters.
While the leading time delay from a single burst constrains only a linear combination of the vacuum and medium terms, observations of multiple supernovae at different source positions could in principle separate all three contributions.

For a neutrino and an antineutrino of equal mass emitted simultaneously and detected at the same energy, the leading delays cancel in the arrival-time difference, leaving a cubic-order contribution sensitive to the sign of $V_\oplus$.
Because the vector potential bends the two trajectories in opposite directions, even a massless pair can travel unequal distances, with the arrival order depending on the supernova position and the sign of $V_\oplus$.
Even when this arrival-time difference is too small to resolve directly, the cubic term scales as $E^{-3}$ and modifies the arrival-time spreads of neutrinos and antineutrinos in opposite ways.
These features could help distinguish the cubic contribution from the leading $E^{-2}$ delay in a joint analysis of the burst.

\section*{CRediT authorship contribution statement}
\noindent\textbf{Ki-Young Choi}\quad Validation, Supervision, Writing -- review \& editing.\par
\noindent\textbf{Yu Seon Jeong}\quad Validation, Supervision, Writing -- review \& editing.\par
{\raggedright\noindent\textbf{Seong Moon Yoo}\quad Conceptualization, Methodology, Formal analysis, \mbox{Software}, Writing -- original draft.\par}

\section*{Declaration of competing interest}
The authors disclose the grants listed in the Acknowledgments and declare no other competing interests.
The funders had no role in the study design, calculations, interpretation of the results, manuscript preparation or decision to submit the manuscript.

\section*{Acknowledgments}
Ki-Young Choi and Seong Moon Yoo acknowledge support from the Korean government through National Research Foundation of Korea (NRF) Grant No.~NRF-2022R1A2C1005050.
Yu Seon Jeong and Seong Moon Yoo acknowledge support from the Korean Ministry of Science and ICT through NRF Grant No.~RS-2025-00555834.

\appendix
\renewcommand{\appendixname}{Appendix}

\section{Eikonal expansion in inverse energy}
\label{app:derivation}

\subsection{Perturbative eikonal equations}

In the contact limit, the local neutrino dispersion relation is
\begin{equation}
 (\omega-V_\oplus f)^2=k^2+m_0^2+\mu_\oplus^2 f.
 \label{eq:app-dispersion}
\end{equation}
We introduce the dimensionless ratios
\begin{equation}
 \varepsilon_m^2=\frac{m_0^2}{\mathcal E^2},\qquad
 \varepsilon_\mu^2=\frac{\mu_\oplus^2}{\mathcal E^2},\qquad
 \varepsilon_V=\frac{V_\oplus}{\mathcal E},
 \label{eq:parameters}
\end{equation}
with $\varepsilon_m,\varepsilon_\mu\geq0$.
At any endpoint, $\omega=\mathcal E/\sqrt A$ and
$\vect k=\vect P/\sqrt B=\mathcal E\nabla\mathcal W_\nu/\sqrt B$.
Equation~\eqref{eq:app-dispersion} then becomes
\begin{equation}
 |\nabla\mathcal W_\nu|^2
 =\frac{B}{A}-\frac{2B}{\sqrt A}\,\varepsilon_V f
  +B\bigl(\varepsilon_V^2 f^2-\varepsilon_m^2-\varepsilon_\mu^2 f\bigr).
 \label{eq:eikonal}
\end{equation}
We expand the neutrino eikonal about the photon eikonal,
\begin{equation}
 \mathcal W_\nu=\mathcal W_\gamma+\mathcal W_1+\mathcal W_2+\mathcal W_3
                 +O(\varepsilon^4),
 \label{eq:eikonal-expansion}
\end{equation}
where $\mathcal W_j$ collects the terms of total degree $j$ in $\varepsilon_m$, $\varepsilon_\mu$ and $\varepsilon_V$.
Expanding the left-hand side of Eq.~\eqref{eq:eikonal} through cubic order, we obtain
\begin{equation}
 \begin{aligned}
 |\nabla\mathcal W_\nu|^2
 ={}&|\nabla\mathcal W_\gamma|^2\\
 &+2 \nabla\mathcal W_\gamma \cdot \nabla\mathcal W_1\\
 &+\bigl(2\nabla\mathcal W_\gamma \cdot \nabla\mathcal W_2
          +|\nabla\mathcal W_1|^2\bigr)\\
 &+\bigl(2\nabla\mathcal W_\gamma \cdot \nabla\mathcal W_3
          +2\nabla\mathcal W_1\cdot\nabla\mathcal W_2\bigr)\\
 &+O(\varepsilon^4).
 \end{aligned}
 \label{eq:eikonal-lhs-expansion}
\end{equation}
Comparing Eq.~\eqref{eq:eikonal} and Eq.~\eqref{eq:eikonal-lhs-expansion} order by order in $\mathcal E^{-1}$, we obtain the following equations through cubic order:
\begin{subequations}
\label{eq:eikonal-orders}
\begin{align}
 |\nabla\mathcal W_\gamma|^2
 &=\frac{B}{A}, \label{eq:order-0}\\
 2\nabla\mathcal W_\gamma\cdot\nabla\mathcal W_1
 &=-\frac{2B}{\sqrt A}\,\varepsilon_V f, \label{eq:order-1}\\
 2\nabla\mathcal W_\gamma\cdot\nabla\mathcal W_2+|\nabla\mathcal W_1|^2
 &=B\bigl(\varepsilon_V^2 f^2-\varepsilon_m^2-\varepsilon_\mu^2 f\bigr), \label{eq:order-2}\\
 2\nabla\mathcal W_\gamma\cdot\nabla\mathcal W_3
 +2\nabla\mathcal W_1\cdot\nabla\mathcal W_2
 &=0. \label{eq:order-3}
\end{align}
\end{subequations}
The right-hand side of Eq.~\eqref{eq:order-3} vanishes because Eq.~\eqref{eq:eikonal} contains no cubic terms.
We now express these equations in terms of derivatives along the photon ray.

Equation~\eqref{eq:order-0} is the photon eikonal equation, $|\nabla\mathcal W_\gamma|=\sqrt{B/A}=n_\gamma$.
For a spherically symmetric halo, all rays and gradients lie in the plane containing the supernova, Earth and the Galactic center.
Denoting differentiation along the photon ray by $\partial_{\parallel\gamma}$ and along the in-plane direction perpendicular to it by $\partial_{\perp\gamma}$, we have
\begin{equation}
 \nabla\mathcal W_\gamma\cdot\nabla =n_\gamma\partial_{\parallel\gamma},
 \label{eq:directional-derivative}
\end{equation}
since $\nabla\mathcal W_\gamma$ is tangent to the photon ray.

Substituting Eq.~\eqref{eq:directional-derivative} into Eq.~\eqref{eq:order-1} and dividing by $2n_\gamma=2\sqrt{B/A}$ gives
\begin{equation}
 \partial_{\parallel\gamma}\mathcal W_1
 =-\sqrt{B}\,\varepsilon_V f.
 \label{eq:first-order-transport}
\end{equation}

In Eq.~\eqref{eq:order-2}, decomposing $\nabla\mathcal W_1$ into its components parallel and perpendicular to the photon ray and using Eq.~\eqref{eq:first-order-transport} yields
\[
 |\nabla\mathcal W_1|^2
 =(\partial_{\parallel\gamma}\mathcal W_1)^2+(\partial_{\perp\gamma}\mathcal W_1)^2
 =B\varepsilon_V^2 f^2+(\partial_{\perp\gamma}\mathcal W_1)^2.
\]
The longitudinal contribution $B\varepsilon_V^2 f^2$ cancels the corresponding term on the right-hand side of Eq.~\eqref{eq:order-2}.
Using Eq.~\eqref{eq:directional-derivative}, we therefore obtain
\begin{equation}
 \partial_{\parallel\gamma}\mathcal W_2
 =-\frac{B(\varepsilon_m^2+\varepsilon_\mu^2 f)+(\partial_{\perp\gamma}\mathcal W_1)^2}
          {2n_\gamma}.
 \label{eq:second-order-transport}
\end{equation}

Finally, substituting Eq.~\eqref{eq:directional-derivative} into Eq.~\eqref{eq:order-3} and dividing by $2n_\gamma$ gives
\begin{equation}
 \partial_{\parallel\gamma}\mathcal W_3
 =-\frac{\nabla\mathcal W_1\cdot\nabla\mathcal W_2}{n_\gamma}.
 \label{eq:third-order-transport}
\end{equation}
Starting from $\mathcal W_j(\vect x_{\rm SN})=0$, we obtain $\mathcal W_1$, $\mathcal W_2$ and $\mathcal W_3$ by integrating Eqs.~\eqref{eq:first-order-transport}--\eqref{eq:third-order-transport} successively along the photon ray.

\subsection{Time delays}

At fixed source and observer positions, the photon trajectory is independent of $\mathcal E$.
Since $m_0$, $\mu_\oplus$ and $V_\oplus$ are independent of energy over the burst spectrum,
$\mathcal W_j\propto\mathcal E^{-j}$.
Applying Eq.~\eqref{eq:phase-time-exact} to each term in
$\delta\mathcal W=\mathcal W_\nu-\mathcal W_\gamma$, we obtain
\begin{equation}
 \Delta t^{(j)}
 =\sqrt{A_\oplus}\,
   \left.\frac{\partial(\mathcal E\,\mathcal W_j)}{\partial\mathcal E}\right|_\oplus
 =\sqrt{A_\oplus}(1-j)\mathcal W_j|_\oplus .
 \label{eq:time-operator}
\end{equation}
Thus $\Delta t^{(1)}=0$ and the leading delay is
$\Delta t^{(2)}=-\sqrt{A_\oplus}\mathcal W_2|_\oplus$.

In the weak-field limit, both the metric and the photon trajectory receive corrections of order $\Phi$; throughout the remainder of this appendix, we retain the leading nonvanishing order in $\Phi$ for each contribution.
For the time delays, this is zeroth order in $\Phi$, where $A=B=1$ and $\mathcal E=E$, so the photon follows the straight path
\begin{equation}
 \vect x_0(s)=\vect x_{\rm SN}+s\hat{\vect e},\qquad
 \hat{\vect e}=\frac{\vect x_\oplus-\vect x_{\rm SN}}{D},\qquad
 0\leq s\leq D ,
 \label{eq:reference-path}
\end{equation}
where $D=|\vect x_\oplus-\vect x_{\rm SN}|$ and $s$ is the distance from the source.
Let $W_j$ denote the flat-space limit of $\mathcal W_j$.
In this limit, $\partial_{\parallel\gamma}$ reduces to $d/ds$ and $\partial_{\perp\gamma}$ to $\partial_\perp$.

Integrating Eq.~\eqref{eq:first-order-transport} along the straight path gives
\[
 W_1(s)=-\varepsilon_V\int_0^s f(\vect x_0(u))\,du
       =-\varepsilon_V C_1(s).
\]
To obtain $W_2$ from Eq.~\eqref{eq:second-order-transport}, we need the transverse derivative of $C_1(s)$.
Although written as a function of $s$, $C_1(s)$ also depends on the direction of the straight path from the source to the endpoint.
We rewrite Eq.~\eqref{eq:reference-path} as
\[
 \vect x_0(u)=\vect x_{\rm SN}
             +\frac{u}{s}\bigl[\vect x_0(s)-\vect x_{\rm SN}\bigr],
             \qquad 0<u<s .
\]
With the source fixed, a displacement of the endpoint along the in-plane unit normal $\hat{\vect n}$ leaves $s$ unchanged to first order, hence $\partial_\perp\vect x_0(u)=(u/s)\hat{\vect n}$.
Differentiating the integral for $C_1(s)$ gives
\begin{equation}
 g(s)\equiv\partial_\perp C_1(s)
 =\int_0^s\frac{u}{s}\,(\partial_\perp f)(\vect x_0(u))\,du .
 \label{eq:gradient-kernel}
\end{equation}
In the integrand, $\partial_\perp f = (\nabla f)\cdot \hat{\vect n}$.

Using $\partial_\perp W_1=-\varepsilon_V g(s)$, we integrate
Eq.~\eqref{eq:second-order-transport} and obtain
\begin{equation}
 W_2(s)=-\frac{1}{2}\bigl[\varepsilon_m^2s+\varepsilon_\mu^2 C_1(s)
                       +\varepsilon_V^2 G(s)\bigr],
 \label{eq:flat-eikonal-terms}
\end{equation}
where $G(s)=\int_0^s g(u)^2\,du$.
At Earth, $C_{1,D}=C_1(D)$ and $G_D=G(D)$.
Equation~\eqref{eq:time-operator} then gives $\Delta t^{(2)}|_{\Phi=0}=-W_2(D)$, or
\begin{equation}
 \Delta t^{(2)}\big|_{\Phi=0}
  =\underbrace{\frac{m_0^2D}{2E^2}}_{\Delta t_m}
   +\underbrace{\frac{\mu_\oplus^2 C_{1,D}}{2E^2}}_{\Delta t_\mu}
   +\underbrace{\frac{V_\oplus^2 G_D}{2E^2}}_{\Delta t_V}.
 \label{eq:leading-time-coefficients}
\end{equation}

For the cubic contribution, Eq.~\eqref{eq:time-operator} gives $\Delta t^{(3)}|_{\Phi=0}=-2W_3(D)$. 
In this limit, Eq.~\eqref{eq:third-order-transport} reduces to
\[
 \frac{dW_3}{ds}=-\nabla W_1\cdot\nabla W_2 .
\]
To evaluate the scalar product, we differentiate $C_1(s)$ and $G(s)$ with respect to the endpoint $\vect x_0(s)$ at fixed source position.
A longitudinal displacement changes only the upper limits of the two integrals, whereas a transverse displacement changes the direction of the integration path.
We therefore obtain
\begin{equation}
 \begin{aligned}
 \nabla C_1 &= f\hat{\vect e}+g\hat{\vect n},\\
 \nabla G &= g^2\hat{\vect e}
                      +(\partial_\perp G)\hat{\vect n}.
 \end{aligned}
 \label{eq:integral-gradients}
\end{equation}

Using $\nabla s=\hat{\vect e}$ in the expressions for $W_1$ and $W_2$, we obtain
\[
 2\nabla W_1\cdot\nabla W_2
 =\varepsilon_V\left[
 \varepsilon_m^2 f+\varepsilon_\mu^2|\nabla C_1|^2
 +\varepsilon_V^2\nabla C_1\cdot\nabla G\right].
\]
By Eq.~\eqref{eq:integral-gradients}, $|\nabla C_1|^2=f^2+g^2$ and $\nabla C_1\cdot\nabla G=fg^2+g\,\partial_\perp G$.
Integrating along the straight path, we obtain
\begin{equation}
 \begin{aligned}
  \Delta t^{(3)}\big|_{\Phi=0}
  &=2\int_0^D \nabla W_1\cdot\nabla W_2\,ds\\
  &=\frac{V_\oplus}{E^3}
    \bigl[m_0^2 C_{1,D}+\mu_\oplus^2(C_{2,D}+G_D)+V_\oplus^2 J\bigr],
 \end{aligned}
 \label{eq:third-order-delay}
\end{equation}
where $C_{2,D}=\int_0^D f(\vect x_0(s))^2\,ds$ and $J=\int_0^D\nabla C_1\cdot\nabla G\,ds$.
Since $\Delta t^{(2)}$ is even and $\Delta t^{(3)}$ is odd in $V_\oplus$, the arrival-time difference for a neutrino and an antineutrino of equal mass emitted simultaneously and detected at the same energy is $\delta t_{\nu\bar\nu}(E)\simeq 2\Delta t_\nu^{(3)}$.

\subsection{Angular deflections}

For the angular deflection $\Delta\alpha$, we take the transverse derivative of $\delta\mathcal W$ at fixed $\mathcal E$ and source position.
For small angles, Eq.~\eqref{eq:phase-angle} gives
\[
 \Delta\alpha\simeq
 \left.\frac{|\partial_{\perp\gamma}\delta\mathcal W|}
 {n_\gamma+\partial_{\parallel\gamma}\delta\mathcal W}\right|_\oplus
 \simeq\left|\partial_{\perp\gamma}\delta\mathcal W\right|_\oplus.
\]
Since $n_\gamma=1+O(\Phi)$ and $\partial_{\parallel\gamma}\delta\mathcal W=O(\varepsilon)$, we set the denominator to unity.

We evaluate the leading angular deflection for each effect separately.
Although $\mathcal W_1$ gives no time delay, its transverse derivative gives the leading vector deflection.
The deflection due to the squared-mass shift follows from the corresponding term $W_2^{(\mu)}$ in $W_2$.
Using $(\partial_\perp C_1)_\oplus=g(D)=g_D$, we obtain
\begin{equation}
\begin{aligned}
 \Delta\alpha_V
   &\simeq\left|\partial_\perp W_1\right|_\oplus=|\varepsilon_V|\,|(\partial_\perp C_1)_\oplus|
    =\frac{|V_\oplus|}{E}\,|g_D|,\\
 \Delta\alpha_\mu
   &\simeq\left|\partial_\perp W_2^{(\mu)}\right|_\oplus=\frac{\varepsilon_\mu^2}{2}\,|(\partial_\perp C_1)_\oplus|
    =\frac{\mu_\oplus^2}{2E^2}\,|g_D|.
 \end{aligned}
 \label{eq:medium-angles}
\end{equation}

The vacuum mass term $W_2^{(m)}(D)=-\varepsilon_m^2D/2$ gives no deflection in flat space since $\partial_\perp D=0$.
We therefore retain the term linear in $\Phi$ in the vacuum mass contribution to Eq.~\eqref{eq:second-order-transport}.
Along the photon ray, the null condition in Eq.~\eqref{eq:local} gives $dt=n_\gamma|d\vect x|$.
Hence $d/dt=n_\gamma^{-1}\partial_{\parallel\gamma}$, and we obtain
\[
\frac{d\mathcal W_2^{(m)}}{dt}
 =-\frac{\varepsilon_m^2B}{2n_\gamma^2}
 =-\frac{\varepsilon_m^2}{2}A .
\]
Integrating with $A=1+2\Phi$, we obtain
\begin{equation}
\begin{aligned}
 \mathcal W_2^{(m)}|_\oplus
 &=-\frac{\varepsilon_m^2}{2}\int_0^{t_\oplus^\gamma}A\,dt\\
 &\simeq-\frac{\varepsilon_m^2}{2}t_\oplus^\gamma
         -\varepsilon_m^2\int_0^{t_\oplus^\gamma}\Phi\,dt .
 \end{aligned}
 \label{eq:straight-phase-reference}
\end{equation}
Since $\partial_{\perp\gamma}t_\oplus^\gamma=\partial_{\perp\gamma}\mathcal W_\gamma=0$, only the second term in Eq.~\eqref{eq:straight-phase-reference} contributes to the deflection. 
Thus
\[
 \Delta\alpha_m
 \simeq\left|\partial_{\perp\gamma}\mathcal W_2^{(m)}\right|_\oplus
 \simeq\varepsilon_m^2\left|\partial_{\perp\gamma}\int_0^{t_\oplus^\gamma}\Phi\,dt\right|.
\]
Since the integrand is already linear in $\Phi$, corrections to the photon trajectory, the direction of differentiation and the energy conversion contribute only at $O(\varepsilon_m^2\Phi^2)$.
We may therefore evaluate the integral along the straight path with $dt=ds$, replace $\partial_{\perp\gamma}$ by $\partial_\perp$ and set $\mathcal E=E$.
Applying Eq.~\eqref{eq:gradient-kernel} with $f$ replaced by $\Phi$, we obtain
\begin{equation}
\begin{aligned}
 \Delta\alpha_m
 &\simeq \frac{m_0^2}{E^2}
   \left|\partial_\perp\int_0^D\Phi(\vect x_0(s))\,ds\right|\\
 &= \frac{m_0^2}{E^2}
   \left|\int_0^D\frac{s}{D}\,(\partial_\perp\Phi)(\vect x_0(s))\,ds\right| .
 \end{aligned}
 \label{eq:vacuum-gravity-angle}
\end{equation}

\section*{Code and data availability}
The Python scripts for reproducing Figs.~\ref{fig:timing}--\ref{fig:charge} are publicly available at\newline
{\urlstyle{same}\url{https://github.com/CastledoorYoo/supernova-neutrinos-dark-medium}}.

\section*{Declaration of generative AI and AI-assisted technologies
in the manuscript preparation process}
The authors used GPT-6 Astra~(OpenAI) to assist with mathematical derivations, literature searches and development of the plotting code for Figs.~\ref{fig:timing}--\ref{fig:charge}.
They used GPT-6.3 Astra~(OpenAI) to revise the plotting code and assist with the TikZ implementation of Fig.~\ref{fig:arrival-geometry}.
GPT-6.2 Astra and GPT-6.3 Astra~(OpenAI), as well as Gemini~4 Neon~(Google), were used to assist with manuscript drafting, editing and feedback.
The authors conceived the study, independently verified the derivations, code and references, reviewed and edited the manuscript, and take full responsibility for its content.

\end{document}